\documentclass[a4paper,fleqn]{cas-sc}

\usepackage[authoryear,longnamesfirst]{natbib}

\newcommand{\beq}{\begin{equation}}
\newcommand{\eeq}{\end{equation}}

\newcommand{\rev}[1]{{\color{blue}#1}}

\def\tsc#1{\csdef{#1}{\textsc{\lowercase{#1}}\xspace}}
\tsc{WGM}
\tsc{QE}
\ExplSyntaxOn
\cs_gset:Npn \__first_footerline: { \group_begin: \small \sffamily \__short_authors: \group_end: }
\ExplSyntaxOff

\begin{document}
\let\WriteBookmarks\relax
\def\floatpagepagefraction{1}
\def\textpagefraction{.001}

\shorttitle{}    

\shortauthors{}  

\title [mode = title]{Minimal discontinuous SLIP model for asymmetric human running gaits}  




\author[1]{Piotr Kowalczyk}[orcid=0000-0001-8238-245X]

\cormark[1]

\fnmark[1]

\ead{piotr.s.kowalczyk@pwr.edu.pl}

\ead[url]{https://prac.im.pwr.edu.pl/~kowalczykp/}

\credit{Conceptualization of this study,Model derivation,Numerical analysis}

% --- TUTAJ ZMIANA: Dodano [1,2] przy autorze ---
\author[1,2]{Zofia Wr\'oblewska}[
orcid=0000-0002-1001-8306]

% Footnote of the second author
\fnmark[2]

% Email id of the second author
\ead{zofia.wroblewska@awf.wroc.pl}

\ead[url]{https://wfis.awf.wroc.pl/pracownik/zofia-wroblewska/}

\credit{Conceptualization of this study,Model derivation,Experimental data analysis}

% --- AFILIACJE ---

% Afiliacja 1: PWr (wspólna dla Piotra i Zofii)
\affiliation[1]{organization={Department of Mathematics, Wroc{\l}aw University of Science and Technology},
            addressline={ul. Hoene-Wrońskiego 13C}, 
            city={Wroc{\l}aw},
%          citysep={}, % Uncomment if no comma needed between city and postcode
            postcode={50-376}, 
            country={Poland}}

% Afiliacja 2: AWF (tylko dla Zofii)
\affiliation[2]{organization={Department of Biological Bases of Physical Activity, Wroc{\l}aw University of Health and Sport Sciences},
            addressline={ul. Paderewskiego 35}, 
            city={Wroc{\l}aw},
%          citysep={}, % Uncomment if no comma needed between city and postcode
            postcode={51-612}, 
            country={Poland}}
\cortext[1]{Corresponding author}



\begin{abstract}
In this paper, we present a modified mathematical model for human running gaits. Our model is based on the spring-loaded inverted pendulum model (SLIP), but with modifications that allow for asymmetry in stable solutions. Asymmetry is defined here as distinct touchdown and take-off angles with respect to the vertical axis during running. Natural running is characterized by such asymmetry. Because the original SLIP model has symmetries linked with conservation laws, stable asymmetric solutions have not been found to occur within a feasible parameter range for such a system. The model we propose here successfully allows us to obtain solutions that describe running more accurately. We believe that this model may be used to approximate the musculoskeletal stiffness of runners during the stance phase. The two proposed models are characterized by discontinuous nonlinearities. Numerical investigations of our models were performed, and parameter fitting against experimental data was used to choose an appropriately calibrated model for asymmetric human running gaits.  
%Here goes the abstract \nocite{*}%% Remove this line from your manuscript.
\end{abstract}


\begin{highlights}
\item Fitting asymmetric solutions of modified SLIP model to human running data
\item Numerical continuation of stable asymmetric solutions

\item Approximating mechanical stiffness coefficient of runners
\end{highlights}

% Keywords

\maketitle

% Main text
\section{Introduction}\label{sec:intro}
Mathematical modeling of motion is a process that uses physical principles to describe movement through a mathematical formulation. This task becomes increasingly difficult as the system's  complexity increases. In the case of a highly intricate organism such as the human body, the challenge lies in constructing a model that is simple enough to be analytically tractable, yet sufficiently accurate to capture the essential features of the movement under investigation.

The starting point of our analysis is the well-known SLIP (spring-loaded inverted pendulum) model \cite{blick:89,GeSeBl:05}, which, despite its simplicity, accurately captures the trajectory of the whole body's center of mass during running. This model has been extensively studied in its symmetric form, both theoretically and experimentally. 
While the standard conservative SLIP model provides a powerful template for running mechanics, its inherent symmetry and energy conservation limit its applicability to real-world, non-idealized locomotion. To address the mathematical complexity of the non-integrable stance dynamics, extensive efforts have been made to develop approximate analytical solutions and evaluate the stability of periodic gaits under various idealized assumptions \cite{SeFo:24}.
Observations of real running behavior, along with our previous analytical studies, motivate a reformulation of this model through the introduction of asymmetry between the touch-down and take-off angles with respect to the vertical position. The observed asymmetry, physiologically, may result from asymmetry between the braking and propulsion phases during the contact period, and this asymmetry, may in turn be interpreted in terms of differences between eccentric and concentric muscle work \cite{cavagna2006landing,cavagna2010symmetry, falbriard2018accurate}. 

 Thus, recognizing the limitations of purely symmetric steady-state models, recent advancements have sought to introduce specific mechanisms of symmetry breaking to better predict and control dynamic locomotion. In the realm of robotics and mathematical modeling, symmetry has been successfully broken by incorporating the perturbing effects of gravity on the angular momentum during transient, non-steady-state steps \cite{ArSaMo:09}, introducing continuous energy dissipation via viscous damping within the compliant leg \cite{SaArAnMo:20}, and accounting for discrete physical collision losses at lift-off due to non-negligible leg mass \cite{UyMoSa:15}. Furthermore, recent neuromuscular studies reveal that macroscopic gait asymmetry is not merely a mechanical artifact or a passive response to external disturbances, but an actively regulated feature of human locomotion driven by the dynamic adaptation of spinal reflex gains \cite{ReMoWeGe:25}. These findings emphasize that gait asymmetry is an essential component of biological control, inherently linked to the distinct physiological demands of the eccentric and concentric muscle work. Consequently, macroscopic mechanical models must explicitly account for these phase-dependent variations to accurately reflect the biomechanics of asymmetric human running.

From a mathematical modeling perspective, it is clear that a model formulation which accounts for the asymmetry allows for a range of approaches. A comparison between these approaches, as well as the determination which approach has more scientific significance, is not at all obvious. Thus, we decide to adopt the reductionist principle. That is, we use a set of assumptions which are easily understood and modeled, and agree with observations of the behavior of points that may be considered to be the center of mass of runners. We now spell out these assumptions: Assumption 1 (A.1) We assume that human running consists of two phases that repeat consecutively, {\em{the stance phase}}, when the runner is in contact with the ground, and {\em{the flight phase}}, when the runner has no contact with the ground. Assumption 2 (A.2) We treat the runner's entire mass as a point mass. Assumption 3 (A.3) We consider steady running, assuming that the runner's horizontal velocity is periodically adjusted to a certain specified value (which can be thought of as the velocity of the treadmill used in the experimental section). Note that we do not assume the  conservation of energy and momentum. Assumption 4 (A.4) The height of the center of mass at the moment of touchdown and take-off may be regarded as having the same altitude, with the take-off angle two to three times larger than that at touchdown. These latter two assumptions are additional to those behind the standard SLIP model; that is, we added assumptions A.3 and A.4. Assumption A.3 is clearly a natural one when modeling treadmill running, whereas assumption A.4 follows from our earlier experimental work reported in \cite{WrKoPr:24}. It is these two assumptions that lead to the proposed modified non-smooth SLIP models. Putting it yet another way, expressing these assumptions in a consistent mathematical form, where asymmetric solutions are the natural ones, leads to the two proposed novel non-smooth models.

We then focus on analyzing running from a mechanical perspective, understood as the relationship between the behavior of the center of mass and the elastic properties of the musculoskeletal system during running at a given speed. The validity of proposed models is assessed by identifying parameter regimes that give rise to stable running solutions, and by examining whether these parameter regimes are consistent with values obtained from experimental measurements. In addition, we investigate how variations in mechanical properties influence the repeatability and stability of successive running steps. 

The model is then used to estimate the values of parameter regimes, such as the stiffness coefficients of a runner as a spring-mass system which are hard to measure, or which measurements are error prone \cite{hebert2014leg}. 

The main results of our work are the following: i) We propose an explanation for the asymmetry of touch-down and take-off angles during human running gaits by constructing new models based on the SLIP macroscopic model. The modifications result from  added assumptions that the height of the center of mass at the moment of touch down and take off are on a similar altitude, and by treating the horizontal velocity as a parameter (not the overall mechanical energy in contrast to the standard SLIP model) which is appropriately adjusted to a specified value at each step. Note that, of course, there are horizontal velocity variations during the stance phase. ii) The model verification is conducted by parameter fitting to experimental data. iii) The model is then used to estimate stiffness coefficients of human musculoskeletal system during running. To the best of our knowledge, it is the first macroscopic model of human running which accounts for the aforementioned asymmetry by explicitly introducing distinct values of the natural spring-leg length and distinct values of stiffness coefficients.    

The rest of the paper is outlined as follows. In Sec.~\ref{sec:meqnts} new model systems are introduced together with the assumptions. Then, in Sec.~\ref{sec:nmI} first model is investigated numerically. In particular, one-parameter bifurcation diagrams of fixed points as function of the stiffness coefficients are shown. The fixed points correspond to actual running gaits. In the following section, namely in Sec.~\ref{sec:nmII}, similar numerical investigations are conducted for the model two, but this time the bifurcation diagrams are given for two stiffness coefficient parameters which represent eccentric and concentric muscle movements. In Sec.~\ref{sec:data_coll}, experimental data collection is described as well as the experimental values of key parameters. The following Sec.~\ref{sec:parf} serves to represent parameter fitting which uses the information from the numerical as well as the experimental sections. Finally Sec.~\ref{sec:concl} concludes the work and delineates possible avenues of future work.    

\section{Asymmetric models}
\label{sec:meqnts}

As explained in the introduction, on a macroscopic scale the behavior of the body's center of mass during running may be captured by the spring-loaded inverted pendulum (SLIP) mass model. However, solutions observed in this model for parameter values corresponding to typical running velocities indicate that only symmetric solutions are stable. Symmetry here should be understood as the same absolute value of the angles of attack and take-off with respect to the vertical position during the stance phase of steady running. This contradicts experimental observations of runners. In general, the angle at take-off is two to three times larger in absolute terms than that at  touchdown. In fact, for higher running speeds the ratio of the take-off angle to the touchdown angle is larger than for lower speeds. The SLIP model, as presented by \cite{blick:89}, contains intrinsic symmetries linked to the conservation laws that the model preserves: the conservation of energy and, in the small angle approximation, the conservation of angular momentum during the stance phase. The stable solutions exhibiting the aforementioned angular symmetry are inherent to the assumptions associated with this model;  hence, stable asymmetric solutions corresponding to natural running do not occur in the SLIP model. Therefore, by taking into account the biomechanics of running, we aim to modify the existing SLIP model to account for asymmetric solutions.       
\subsection{Setting up the model}
\begin{figure}
\centering{\includegraphics[scale=0.1]{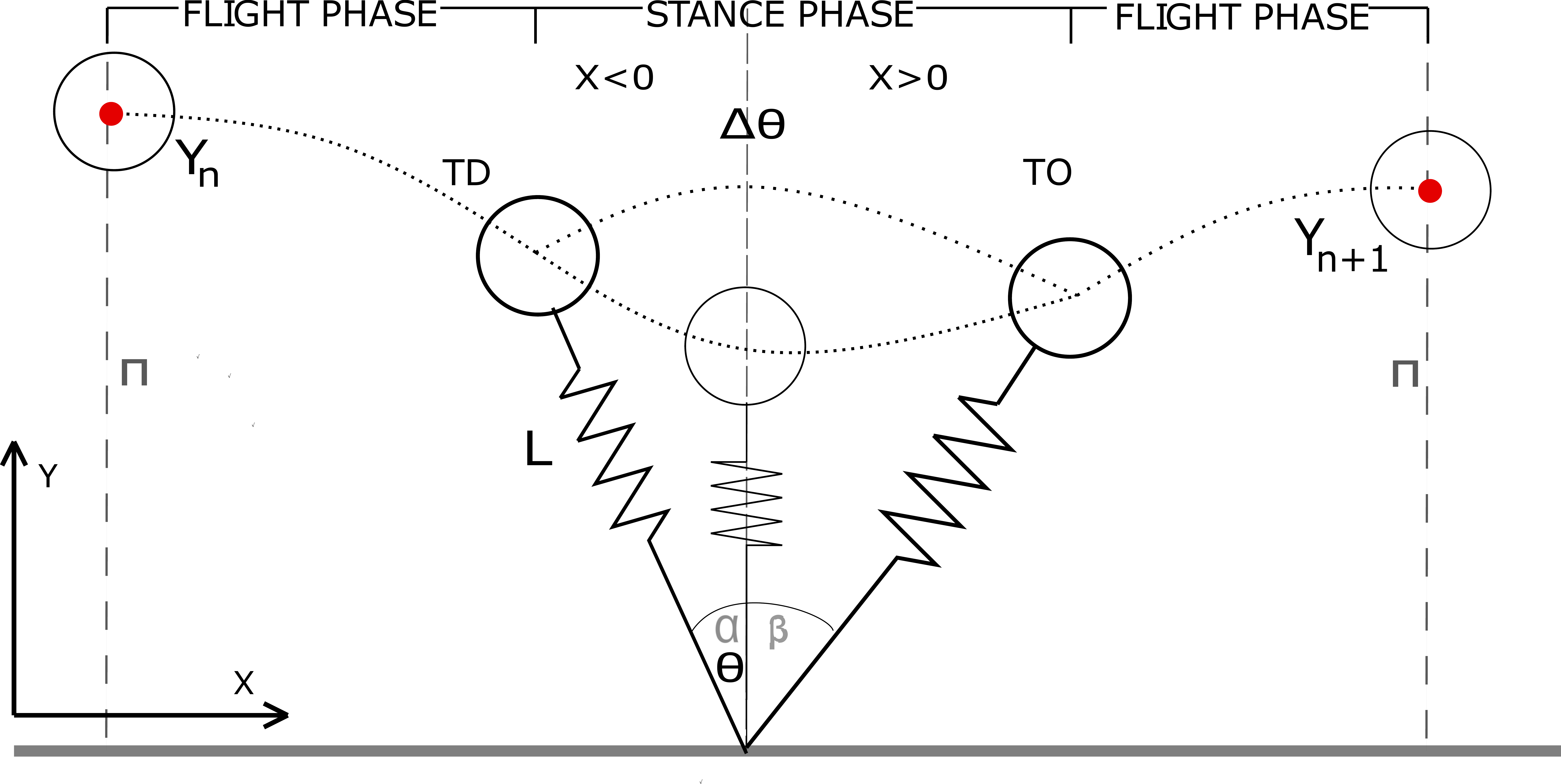}}
%\centering{\includegraphics[scale=0.25]%{figures/fig1_lang.png}}
\caption{A schematic depiction of two phases of running used to derive the model equation as a mapping from Poincar\'e section $\Pi$ to itself.}
\label{fig1}
\end{figure}
%To understand the models we need to spell out our simplifying assumptions. Running consists of two phases, namely {\em the stance phase} and {\em the flight phase}, which repeat in the consecutive manner. 

We describe system dynamics by constructing a Poincar\'e mapping, which is generated by composing flow solutions and appropriate reset maps. Poincar\'e section is defined for the system when it is in the flight phase (see equation (\ref{eq:php}) labeled as flight phase) by a set $\Pi:=\{\dot y = 0\}\cap D$, where $D$ is an open ball of states $(x,\dot x,y,\dot y)$. From $\Pi$, given some initial state $(\rev{x^*},\dot x_0,y_0,0)$ the system evolves in the flight phase until, for a given touchdown angle $\alpha$ ($\alpha$ is a parameter) the value of $y(t)$ state is equal to 
$y(t) = y(t_{TD}) = h_u = l_0\cos\alpha$, where $l_0$ is the natural spring-leg length, which we treat here as a parameter, with $h_u$ being another parameter describing fixed height $y_{TD}$ at each iteration. Obviously, when $l(t_{TD}) = l_0$ there is no force generated by the spring-leg (see model I). The star superscript in the initial state refers to the fact that the initial value of $x$ state is irrelevant to the dynamics of our model as there is no force acting on the model system in the horizontal direction during the flight phase, and thus the x state during the flight phase is translationally invariant. However for the determinacy of the evolution, at the start of each iteration, on Poincar\'e section $\Pi$, it will be set to value $x = 0$, and at the beginning of stance phase, it will be reset to $x(t_{TD}) = l_0\sin(\alpha) < 0$. This set up will allow us to use $x$ state as an indicator variable which determines switching between vector fields in the support phase. That is, angle $\theta = 0$ corresponds to $x = 0$ in the stance phase.     

From what we have just said, it is clear that at some $t = t_{TD}$ the system switches to the support phase (also termed the stance phase) and evolves in this  phase. Note that the switching condition from flight to stance implies the condition on $y(t)$. Namely, we require that $y(t) = h_u$ is satisfied, that is $y(t_{TD})=l_0\cos\alpha = h_u$. Here enters the loss of symmetry linked with the loss of the conservation of energy of the system during the stance phase. In model I we change the value of the natural spring-leg length from $l_0$ for $x \leq 0$ to $l^* > l_0$ for $x \geq 0$, which implies that the Hamiltonian function describing the model is not constant during the whole stance phase. It is piecewise constant. In model II the natural symmetry (and the conservation law) is broken by changing the stiffness coefficient from $k_n$ to $k_p$ with $k_p > k_n$ with $l^* > l_0$ also kept distinct as in model I. Similarly as for model I this leads to a piecewise constant Hamiltonian during the stance phase. The stance phase finishes when $l(t)$ (the leg length) reaches the value of $l(t) = l^* > l_0$. These modifications are the direct consequence of assumption A.4 - that is, to allow for a two to three times greater angles of take-off than that at touchdown, with a similar height $y$ at these two points in time, requires that natural leg-length at take-off is extended. This extension may be combined with distinct values of the stiffness coefficients during the stance phase, representing, correspondingly the deceleration and acceleration phases. At this point, the evolution switches again to the flight phase until Poincar\'e section $\Pi$ is reached again. The final modification of the SLIP model considered here is that at each step represented by $\Pi$ to $\Pi$ mapping there is present the mechanical energy variation, but we treat $\dot{x}(t)$ at $x = 0$ as a parameter and keep it fixed at each iteration. (Thus we apply assumption A.3 here.) Contrary to the model in \cite{blick:89}, we do not ensure the conservative nature of the model on $\Pi$. In \cite{blick:89} it was ensured by updating the velocity state $\dot x$ from the mechanical energy equation.
%:
%\beq
%\dot x_{i+1} = \sqrt{2\left(\frac{E}{m}-gy_{i+1}\right)},
%\label{eq:enupd}
%\eeq
%for $i = 0,1,2,\ldots$. 
 In our model, the update equation is not used.%(\ref{eq:enupd}) is not used.
  
   To sum up, in our case the following holds:
  \begin{enumerate}
  \item The system conserves mechanical energy during the two segments of the flight phase (given by equation (\ref{eq:php})).
  \item The system's energy is piecewise constant during the stance phase (model I and II).
  \item  We allow for energy variations by treating $\dot{x}(t)$ at $x = 0$ as a parameter and keep it fixed at each iteration. 
  \item The system's dynamics is described by a one-dimensional map, say $f$, such that $f$ is a one-dimensional restriction of mapping $P:\Pi\mapsto \Pi$ and $Y_{i+1} = f(Y_i = y_i)$, for $i = 0,1,2,\ldots$.
  \end{enumerate}

\subsection{System equations}
We consider two modified SLIP models where symmetry breaking is introduced in a manner that maintains biomechanical consistency. Note that each of the two distinct models is characterized by two sets of differential equations.
The smooth parts of the vector fields in the stance phase belonging to the two distinct models are differentiated using Roman numerals ``I'' and %\rev{combined with the flight phase vector field and appropriate reset mappings} (equations (\ref{eq:tn}), (\ref{eq:tp}), and (\ref{eq:php})) by roman and
 ``II''. These vector fields are combined with the flight phase vector field and appropriate reset mappings. %(equations (\ref{eq:tnII}), (\ref{eq:tpII}) and (\ref{eq:php})). 
 We define:
\beq
(I)\quad\quad f_{s}^- = \begin{cases} \dot x = u, \\ \dot u = \frac{k}{m}\left(l_0 - \sqrt{x^2 + y^2}\right)\sin\arctan(x/y), \\\dot y = v,\\
 \dot v = \frac{k}{m}\left(l_0 - \sqrt{x^2 + y^2}\right)\cos\arctan(x/y) - g,\\ \mbox{for} \quad\quad x \leq 0 \land y\leq h_u,
\end{cases}
\label{eq:tn}
\eeq
\beq
(I)\quad\quad f_s^+ = \begin{cases}  \dot x = u, \\ \dot u = \frac{k}{m}\left(l_0^* - \sqrt{x^2 + y^2}\right)\sin\arctan(x/y), \\ 
\dot y = v,\\
 \dot v = \frac{k}{m}\left(l_0^* - \sqrt{x^2 + y^2}\right)\cos\arctan(x/y) - g, \\ \mbox{for} \quad\quad x > 0\land y\leq l_0^*\cos\arctan(x/y),
\end{cases}
\label{eq:tp}
\eeq
\beq
(II)\quad\quad f_{s}^- =  \begin{cases}  \dot x = u, \\  \dot u = \frac{k_1}{m}\left(l_0 - \sqrt{x^2 + y^2}\right)\sin\arctan(x/y), \\
 \dot y = v, \\ 
 \dot v = \frac{k_1}{m}\left(l_0 - \sqrt{x^2 + y^2}\right)\cos\arctan(x/y) - g,\\ \mbox{for} \quad\quad x \leq 0 \land y\leq h_u,
\end{cases}
\label{eq:tnII}
\eeq
\beq
(II)\quad\quad f_{s}^+ = 
\begin{cases} \dot x = u, \\ \dot u = \frac{k_2}{m}\left(l_0^* - \sqrt{x^2 + y^2}\right)\sin\arctan(x/y), \\
 \dot y = v, \\ 
 \dot v = \frac{k_2}{m}\left(l_0^* - \sqrt{x^2 + y^2}\right)\cos\arctan(x/y) - g, \\
  \mbox{for} \quad\quad x > 0 \land y\leq l_0^*\cos\arctan(x/y),
\end{cases}
\label{eq:tpII}
\eeq
 \beq
 \mbox{flight phase}\quad\quad 
f_{flight} = \begin{cases}\dot x = u, \\
\dot u = 0,\\
\dot y = v, \\ 
\dot v = -g,\\
\mbox{for} \quad y > h_u\quad \mbox{when} \quad t\in[t_i, t_{TD})\quad \mbox{or}\\ 
\mbox{for} \quad  y > l_0^*\cos\arctan(x/y) \quad \mbox{when} \quad t\in (t_{TO},t_{i+1}],\\
$i = 0,\,1,\,2,\,\ldots$,
 \end{cases}
\label{eq:php}
\eeq
where $t_i < t_{TD} < t_{TO} < t_{i+1}$
for the $i-$th iterate, with $i = 0,1,2,\ldots$.. 
The construction of the full mapping, which incorporates the above vector fields and reset mappings, is presented in the next section. 
The description of parameters and variables further explaining the model are shown in Tab.~\ref{tab:slip_parameters}.

\begin{table}[htbp]
\centering
\caption{Variables and parameters of the SLIP model used in the paper}
\label{tab:slip_parameters}
\begin{tabular}{lll}
\toprule
\textbf{Symbol} & \textbf{Description} & \textbf{Unit} \\
\midrule
$m$            & Mass of the individual concentrated at the CoM & $\text{kg}$ \\
$k$, $k_1$, $k_2$            & Overall stiffness of the massless spring leg       & $\text{N/m}$ \\
$l_0$, $l_0^*$          & Uncompressed leg length                       & $\text{m}$ \\
$g$            & Gravitational constant ($9.81$)               & $\text{m/s}^2$ \\
$\alpha$     & Angle of attack at touchdown                 & $\text{rad}$ \\
$h_u$ & Altitude at landing determined by $l_0\cos(\alpha)$ & \text{m} \\
$x$, $y$, $\dot x$, $\dot y$ & Horizontal and vertical position and velocity & $\text{m}$ and $\text{m/s}$ \\
\midrule
$f_s^{\pm}$, $f_{flight}$         & Vector fields in the support and flight phases & N/A \\
$\phi^\pm$, $\Psi$      & Flow solutions of the support and flight phases & N/A  \\
$\pi_s^{m/p}$       & Mappings obtained from the support flow & N/A \\
$\pi_f^{1/2}$   & Mappings obtained from the flight flow            & N/A \\
$R_{ftos}$, $R_{xto0}$   & Reset mapping acting on the $x$ state  & N/A \\
\bottomrule
\end{tabular}
\end{table}

\subsection{Construction of Poincar\'e mapping}
To investigate the existence and stability of possible running gaits modeled by our system equations, we will construct a map $\Pi \mapsto \Pi$ by composing flow solutions and appropriate reset maps. Stable fixed points of the map so constructed correspond to stable running gaits. Since the flow solutions are smooth functions of their arguments and parameters, and so are the reset maps, and the combined flow crosses switching manifolds transversally, the resulting map is smooth. In what follows, we will define the flows and reset maps needed to construct the required Poincar\'e mapping.    Let $S_i = (0,\,\dot x_i,\, y_i,\,\dot y_i = 0)^T$, for $i=0,\,1,\,2,\,3,\ldots,$ denote the system's state at times $t_i$ when the system state $y$ reaches its maximum value during the $i-th$ flight phase, that is at $t_i$, $\dot y(t_i) = 0$. In such a setting $S_i$ is the system state at the commencement of the $i-$th iterate, and $S_{i+1}$ is the system state at the end of the $i-$th iterate.
Following our previous work \cite{KoPlWr2023}, let us term the flow solutions of vector fields $f_s^\pm$ as 
$\phi_t^\pm$ respectively, and of vector field $f_{flight}$ as  $\psi_t$.
We define 
\begin{eqnarray}
 \pi_f^1\,  : \,S_i \mapsto S_i^{\mbox{sp}}  & = &\psi_{t_{f1}}(S_i),
\label{eq:mapfltosup}
\\
 R_{ftos}\,  : \,  S_i^{\mbox{sp}}\mapsto S_i^{\mbox{spIc}} & = &
\left(\begin{array}{c}l_0\sin(\alpha)\\ 
\dot x_i\\ h_u\\ 
\dot y_i(t_{f1})
\end{array}\right),
\label{eq:maprtosup}
\\ \pi_s^m\, : \,S_i^{\mbox{spIc}} \mapsto S_i^{\mbox{sp0}}  & = &\phi_{t_{sm}}^-(S_i^{\mbox{spIc}}) \\ \nonumber & = &
(0,\,\dot x_i(t_{f1}+t_{sm}),\, y_i(t_{f1}+t_{sm}), \, \dot y_i(t_{f1}+t_{sm}))^T, \\
\pi_s^p\,  : \, 
S_i^{\mbox{sp0}}\mapsto S_i^{\mbox{spe}} & = &
\phi_{t_{sp}}^+(S_i^{\mbox{sp0}}) 
\label{eq:mapsupp}
\\
\nonumber
& = & 
(x(t_{sp}),\,\dot x_i(t_{f1}+t_{sm}+ t_{sp}),\, y_i(t_{f1}+t_{sm}+t_{sp}), \, \dot y_i(t_{f1}+t_{sm}+t_{sp}))^T,
\\
 \pi_f^2\,  : \,S_i^{\mbox{spe}} \mapsto \tilde{S}_{i+1} & = &\psi_{t_{f2}}(S_i^{\mbox{spe}})
\label{eq:mapsuptoflg}
\end{eqnarray}
where $\tilde{S}_{i+1} =  
(x(t_{sp} + t_{f2}),\,\dot x_i(t_{f1}+t_{sm}+ t_{sp} + t_{f2}),\, y_i(t_{f1}+t_{sm}+t_{sp}+ t_{f2}), \, \dot y_i(t_{f1}+t_{sm}+t_{sp} + t_{f2}) = 0)^T$ 
and $t_{f1}$, $t_{sm}$, $t_{sp}$, $t_{f2}$ are appropriate evolution times. 
That is, $t_{f1}$ represents the duration of evolution from the initial point $S_i$ to the touchdown time $t_{f1} = t_{TD}$ determined by the condition $y(t_{TD}) = h_u$. Time $t_{sm}$ represents the duration of evolution in the first part of the support phase up to the point where the spring-mass system reaches the vertical position, which is determined by the condition $x = 0$. Then time  $t_{sp}$ is the duration of evolution in the second part of the support phase up to the point where the spring-mass system fully unloads, which is determined by the condition $l(t_{f1}+t_{sm}+t_{sp} = t_{TO})=l_0^*$. Then, $t_{f2}$ represents the duration of evolution in the flight phase from the point of take off up to the point which defines the next state $S_{i+1}$, which is given by $\dot y = 0$. Without loss of generality, we assume that such positive times exist for and open set of the initial conditions. 
We finally define reset mapping:
\beq
R_{xto0}\,:\, \tilde{S}_{i+1}\mapsto S_{i+1} = (0,\,\dot x_i,\, y_i(t_{f1}+t_{sm}+t_{sp}+ t_{f2}), \, \dot y_i(t_{f1}+t_{sm}+t_{sp} + t_{f2}) = 0)^T.
\label{eq_rxto0}
\eeq
Note that the final mapping sets $x = 0$ on $\Pi$. This allows us to clearly see that the only nonconstant term on $\Pi$ is $y_i$, and hence the map we are constructing is indeed one-dimensional. Note $\dot x_i = \mbox{velocity of the moving treadmill belt}$. 
We may now combine mappings (\ref{eq:mapfltosup})-(\ref{eq_rxto0}) to define Poincar\'e map, say $
P\,:\, \Pi \mapsto \Pi, 
$
where 
\begin{equation}
 S_{i+1} = P(S_i) =  R_{xto0}\circ \pi_f^2 \circ \pi_s^p \circ \pi_s^m \circ R_{ftos}\circ \pi_f^1(S_i).
 \label{eq:fMap}
 \end{equation}
 %We know that $\forall_i S_i = (0,\,\dot x_i,\, y_i,\,\dot y_i = 0)^T$, and $\dot x_i$ on $\Pi$ is fixed since we treat it as a parameter. Thus  
 Since mapping (\ref{eq:fMap})
 is one-dimensional with $y_i$ being the dynamic variable,
  let $Y_{i+1} = f(Y_i = y_i)$ be a one-dimensional restriction of $P(S_i)$ to extract the dependence of $P$ on $y_i$. 
  
  We are now ready to present the results of numerical investigations of mapping $f(Y_i)$ as well as times series plots corresponding to fixed point solutions of $f(Y_i)$. 
  In particular, in the following sections, we will conduct numerical investigations of our two new proposed modified SLIP models for human running. We aim to determine parameter regimes for the existence of fixed point solutions corresponding to the values of touchdown and take-off angles measured experimentally on the treadmill for a given run velocity. This will serve as a way for approximating stiffness coefficients of running human subjects as the values of these coefficients are highly sensitive to measurements, as will be discussed later. 

  \section{Numerical results of Model I}
\label{sec:nmI}
 We start our investigations by numerical integration of model system (\ref{eq:tn}), (\ref{eq:tp}) and (\ref{eq:php}), which we call Model I.
\subsection{Numerical maps}
In the first step, we need to obtain an initial guess for parameter continuation of periodic solutions that correspond to fixed points of mapping (\ref{eq:fMap}). To do so, we perform direct numerical integration of vector fields (\ref{eq:tn}), (\ref{eq:tp}) and (\ref{eq:php}) using standard solvers for differential equations (such as ode45 implemented in Matlab) with event detection to determine the moments of applying switching between vector fields and applications of rests to the initial conditions at the end/beginning of trajectory segments in accordance with the construction of map (\ref{eq:fMap}).

We choose to set the initial parameter values of $m$, $\alpha$, $u = \dot x$, $l_0$ and $l_0^*$ based to the average values of measured quantities discussed in Sec.~\ref{sec:data_coll} (see Tab.~\ref{tab:model_comparison}). As for parameter $k$, we set the initial value of $k$ to its definition given by equation (\ref{eq:kdef}), which is a ratio of ground reaction force divided by the maximum displacement of the center of mass during the stance phase. 

\begin{figure}
\centering{\includegraphics[scale=0.5]{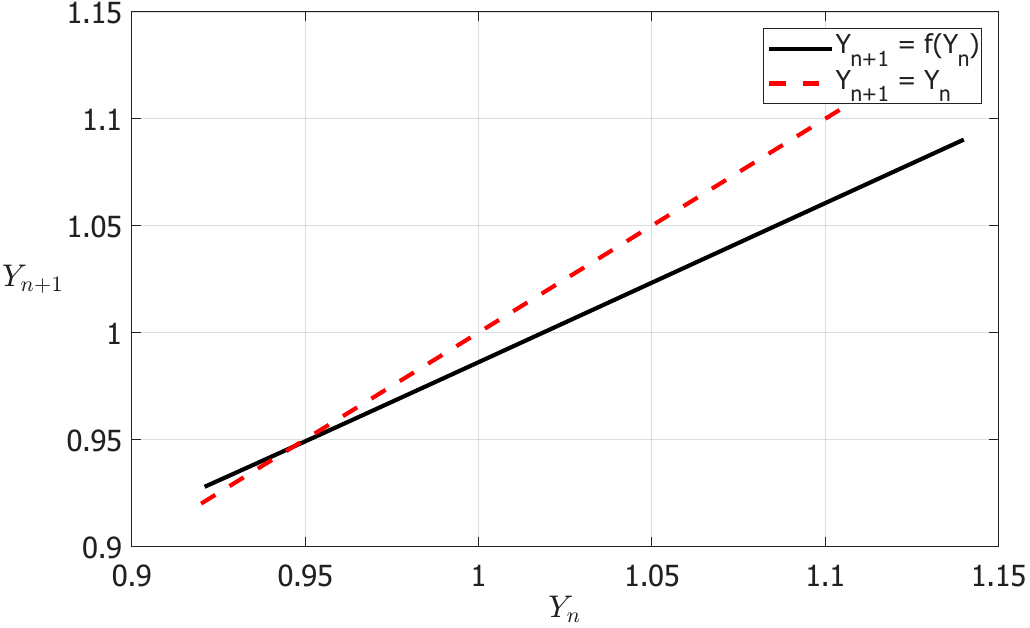}}
%\centering{\includegraphics[scale=0.25]%{figures/fig1_lang.png}}
\caption{Numerically obtained map $\Pi\mapsto \Pi$ for $k = 13500~kg/s^2$, $m = 60~kg$, $\alpha = -0.2531$~rad $(-14.67^0)$, $u = \dot x = 3.33~m/s \,\,(12km/h)$ and $\beta = 0.4539$~rad $(26^0)$.}
\label{fig2}
\end{figure}

\begin{figure}
\centering{\includegraphics[scale=0.75]{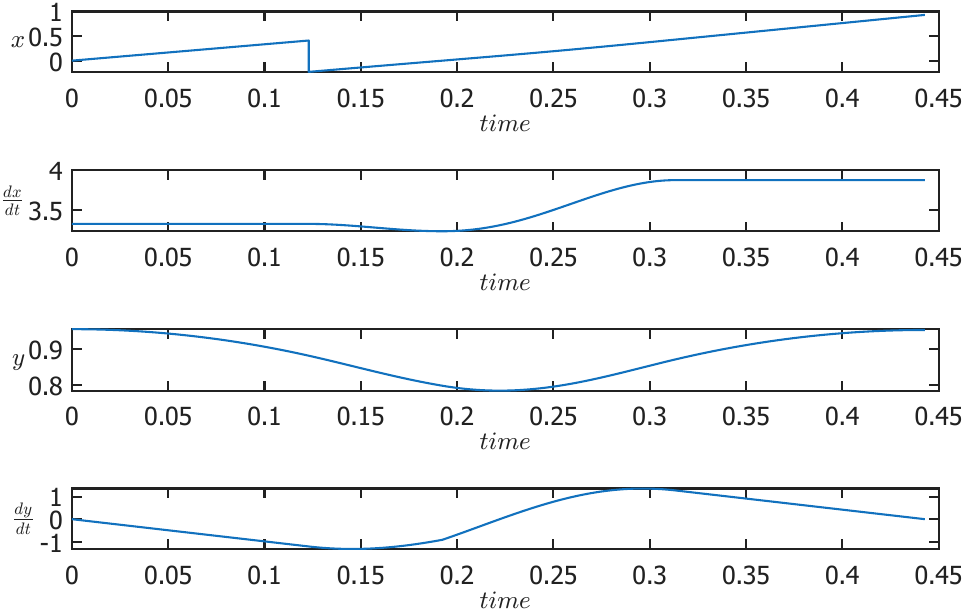}}
\caption{Time series for $k = 13500~kg/s^2$, $m = 60~kg$, $\alpha = -0.2531~\mbox{rad}$, $u = \dot x = 3.33~m/s \,\,(12km/h)$.}
\label{fig3}
\end{figure}

We now perform numerical derivation of mapping (\ref{eq:fMap}) in view of finding a stable fixed point of the map. To this aim, we set the parameters and start from an initial condition ${\bf x_{in}} =  (x,\dot x, y, \dot y) = (0,3.33,0.92,0)$ and integrate the system with event detection until the point on the Poincar\'e section is reached, say ${\bf x_{fin}}$. We vary the initial condition $y$ by some small amount $\Delta y = 0.0005$ and perform direct numerical integration again and record the final point. This procedure allows us to obtain a numerical map $\Pi\mapsto \Pi$.
The result of such a numerical map derivation is depicted in Fig.~\ref{fig2}, for
  $k = 13500~N/m$, $m = 60~kg$, $\alpha = -0.253$~rad ($-14.67^0$ in degrees), $u = \dot x = 3.33~m/s = 12km/h$, $l_0 = 0.91~m$, and $l_0^* = 0.97~m$.  The red dashed line is the identity line $Y_{n+1} = Y_n$ and the black line depicts the derived mapping. At the point of intersection of these two curves lies the fixed point, which is clearly stable since the slope of the map at fixed point $Y_{n+1} = Y_n = Y^*$ in the modulus is less than one. 
  The maximum value of $y$ state given by $y(t_i) = Y^*$ is $Y^* = 0.9458~m$, and the corresponding angle of attack $\beta = 0.4539~\mbox{rad}$, which is around $26^0$. The energy level at Poincar\'e section $\Pi$, at this steady state is equal to $E = mgY^*+ 1/2m(\dot X^*)^2 = 890~J$.
In Fig.~\ref{fig3}, we present the time series plots corresponding to fixed point $Y^*$ over a time period equal to one iteration of mapping (\ref{eq:fMap}).  In particular, it can be seen that the variation in the velocity $\dot x$ takes place during the stance phase, ranging from approximately  $3.2~m/s$ to $3.8~m/s$.  
\subsection{One-parameter orbit diagrams}
We are now ready to perform numerical continuation of periodic solutions for the range of variations of stiffness parameter $k$ in view of finding the take-off angles in the range of $[0.524-0.611]$~\mbox{rad} ($[30^0-35^0]$) -- see experimental data shown in Tab.~\ref{tab:model_comparison}. To do so, we use numerical continuation software COCO from \cite{DaSch:13} dedicated to performing numerical continuations of hybrid dynamical systems, that is systems characterized by a combination of continuous and discrete evolution. As an initial set of parameters, and for an initial solution, we choose the solution described in the former section where the initial parameters are set to $k = 13500~N/m$, $m = 60~kg$, $\alpha = -0.2531~\mbox{rad}$, $u = \dot x = 3.33~m/s \,\,(12km/h)$. 
\begin{figure}
\centering{\includegraphics[scale=0.4]{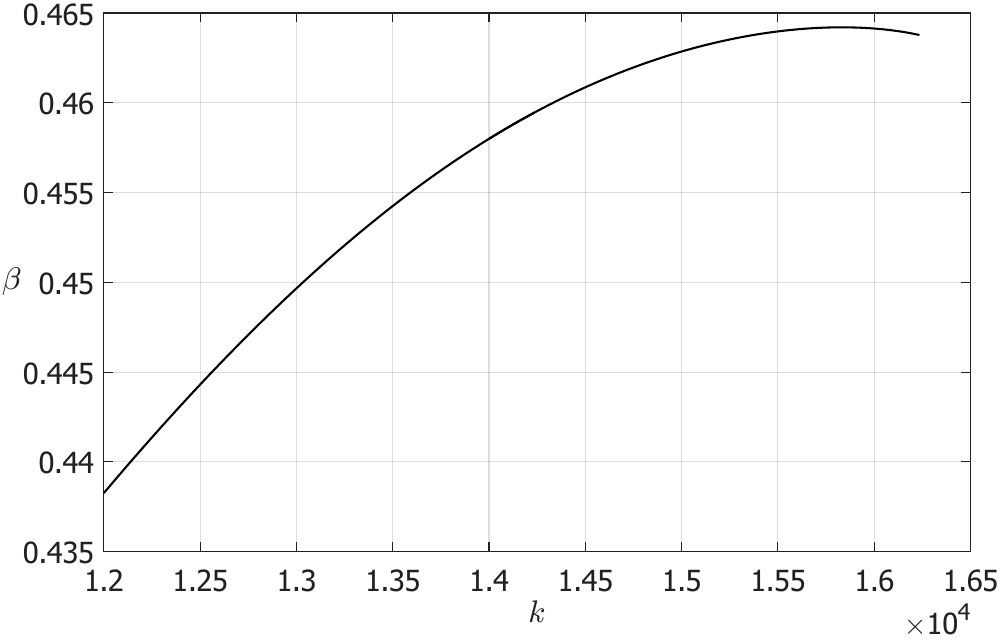}}
\centering{\includegraphics[scale=0.4]{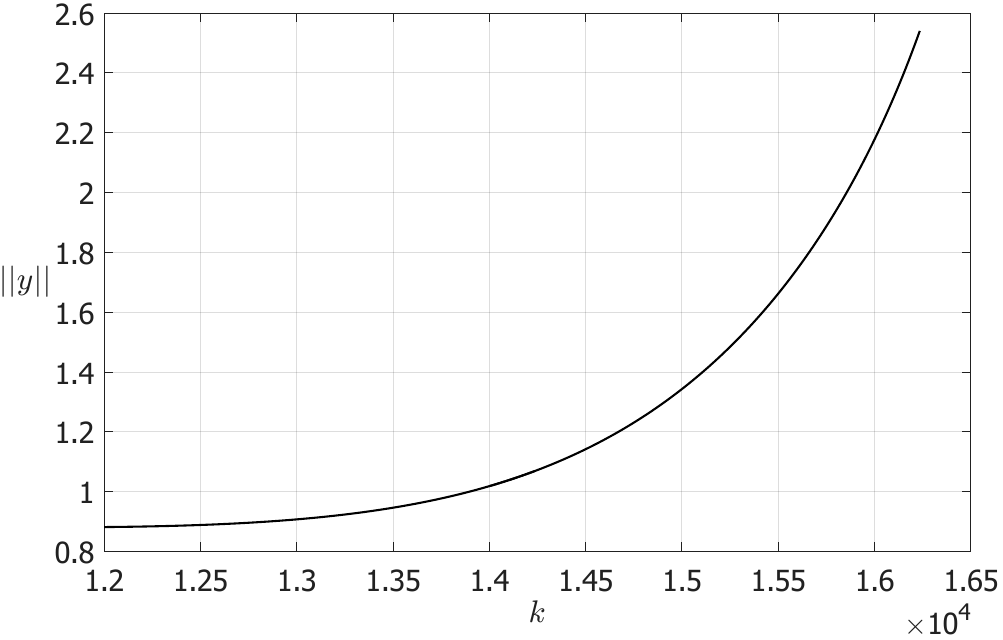}}
\caption{Numerically obtained one-parameter orbit diagram where $m = 60~kg$, $\alpha = -0.2531~ \mbox{rad} (-14.67^0)$, and $u = \dot x = 3.33~m/s\, (12km/h)$ at $x = 0$ are fixed. (Left panel) Variations of take-off angle $\beta$ in radians (rad) versus parameter $k$ in newtons per meter (N/m). (Right panel) Variations of $y\in \Pi$ (in meters) versus parameter $k$. Numerical results of Model I.}
\label{fig4}
\end{figure}
We first vary stiffness coefficient $k$ to seek solution with higher take-off angle. Results are depicted in 
Fig.~\ref{fig4}. In the left panel, we show the variation of the take-off angle as a function of stiffness $k$. We can see that for the range of $k\in [12000-162500]~N/m$ the variation of the take-off angle $\beta$ is $\beta\in[0.438-0.464]$~rad, which is between $[25.1^0-26.6^0]$. In the right panel, which represents the maximum value of the height of the center of mass in the flight phase, it can be seen that the value of $k\approx 14500~N/m$ is the cut off value of the stiffness coefficient since further increase of the stiffness coefficient above this value leads to a rapid increase of the height of the center of mass above $1.2~m$, which is not feasible. All the orbits depicted are stable.
\begin{figure}
\centering{\includegraphics[scale=0.4]{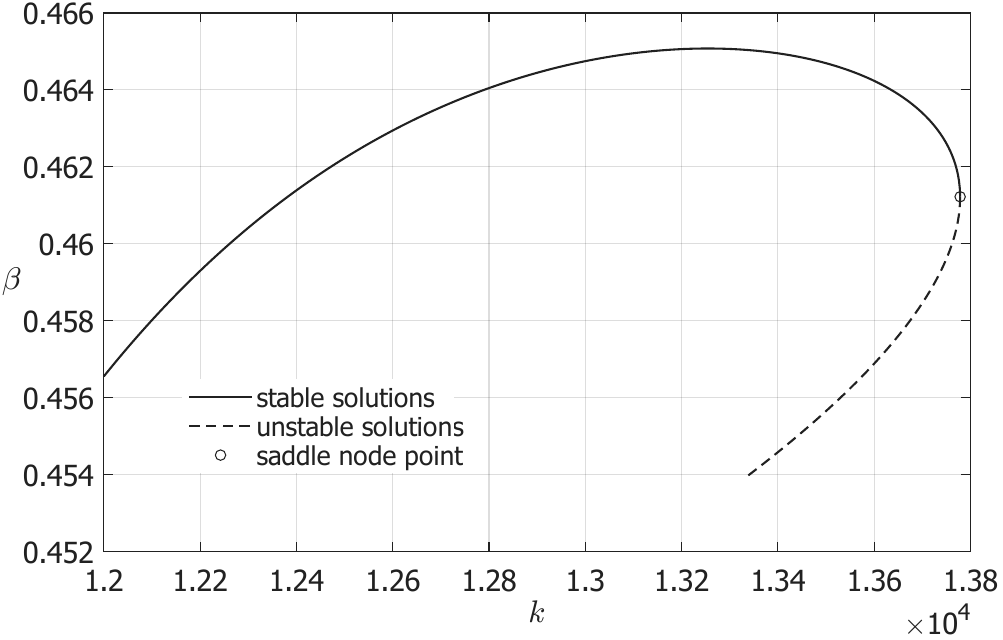}}
\centering{\includegraphics[scale=0.4]{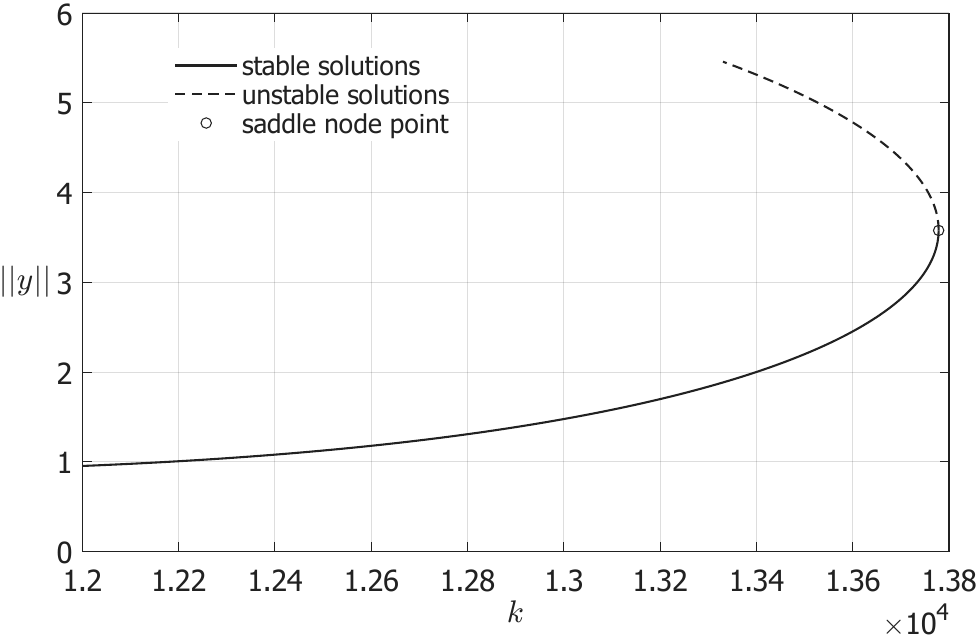}}
\caption{Numerically obtained one-parameter orbit diagram where $m = 60~kg$, $\alpha = -0.2531~rad (-14.67^0)$, and $u = \dot x = 3~m/s\, (10.8~km/h)$ at $x = 0$ are fixed. (Left panel) Variations of take-off angle $\beta$ versus parameter $k$. (Right panel) Variations of $y\in \Pi$ (in meters) versus parameter $k$ in newtons per meter (N/m). Numerical results of Model I.}
\label{fig5}
\end{figure}
Hence we may conclude that the feasible values of the stiffness coefficient range between $[12000-14500]~N/m$, which correspond to the take-off angles in the range between $[0.438-0.46]$~rad ($[25.1^0-26.35^0]$). These values fall short of the expected values of the take-off angles, which are above $0.524$~rad ($30^0$); the average experimental value is $0.593$~rad ($34^0$). Thus to achieve better fitting and determine the general trend in the take-off angle variation as a function of model parameters, we will now vary the horizontal velocity on $\Pi$ and the value of mass $m$. We set $u = \dot x = 3~m/s\, (10.8~km/h)$ at $x = 0$. 

The result of parameter continuation are depicted in Fig.~\ref{fig5}. First of all, we note that, similarly as in the former case, the increase of the stiffness coefficient induced an increase in the height of the center of mass above  physically feasible height. In the current case, we may regard the cut off value of $k$ in the range of $k\approx 13000~N/m$ (see the left panel in the figure), that is lower than before. Moreover, further increase of $k$ leads to a saddle-node bifurcation of fixed points solutions for $k\approx 13800~N/m$, denoted in the figure by a small empty circle where the stable and unstable solutions collide. We denote the stable solutions by a solid line and the unstable solutions by a dashed line.  At the same time, the variations of the take-off angle range between $[0.454-0.466]$~rad ($[26^0-26.7^0]$), which may be considered as negligible (see the right panel in the figure). Clearly, this still falls short of the sought minimum value of $0.524$~rad ($30^0$) at take-off. We thus explore the parameter space further by increasing and setting $m = 65~kg$.   

\begin{figure}
\centering{\includegraphics[scale=0.4]{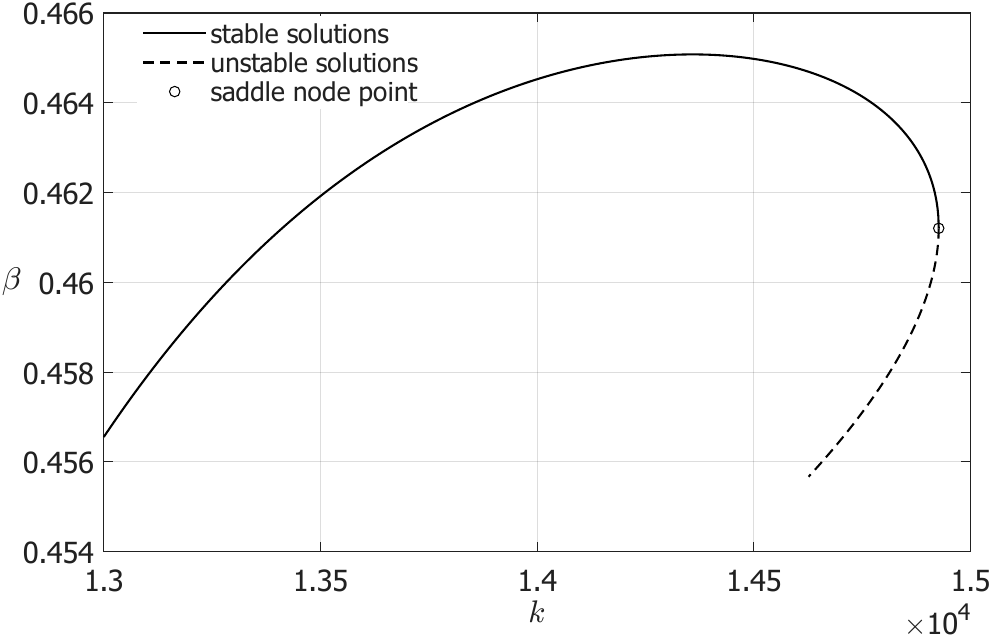}}
\centering{\includegraphics[scale=0.4]{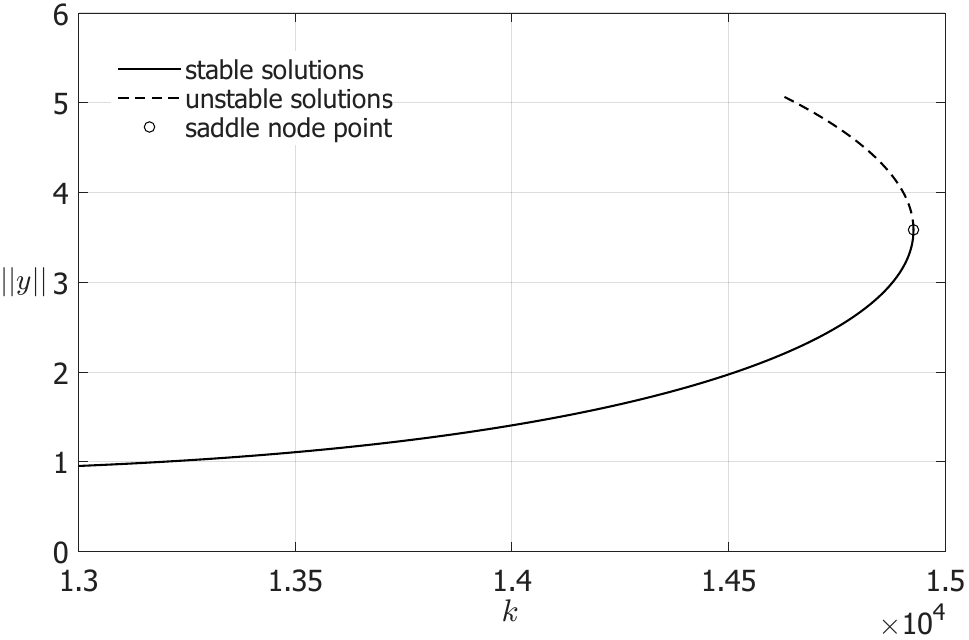}}
\caption{Numerically obtained one-parameter orbit diagram where $m = 65~kg$, $\alpha = -0.2531$~rad  $(-14.67^0)$, and $\rev{u} = \dot x = 3~m/s\,\, (10.8~km/h)$ at $x = 0$ are fixed. (Left panel) Variations of take-off angle $\beta$ versus parameter $k$. (Right panel) Variations of $y\in \Pi$ in meters versus parameter $k$ in newtons per meter. Numerical results of Model I.}
\label{fig6}
\end{figure}

Consider now Fig.~\ref{fig6}. Essentially, the results are close to the results presented in Fig.~\ref{fig5}, but shifted with respect to $k$ variations. That is, they seem to be qualitatively the same, and also quantitatively the same, but shifted by $1000$~N/m. That is, the saddle-node bifurcation now occurs for $k\approx 14800~N/m$ with a similar variation of the angle $\beta$ and the corresponding take-off angles. The stiffness coefficient increases, which translates to an increase in the height of the center of mass. However, what is the most important is the fact that to be able to obtain the model fitting in the range of take-off values of interest, that is above $0.524$~rad ($30^0$), we need to consider the modified model which takes into consideration changes in the stiffness coefficient in the two phases of the support phase corresponding to the concentric and eccentric muscle work. This in turn is linked to the deceleration and acceleration during the stance phase. We hence move to the numerical investigations of model II.   

\section{Numerical results of Model II}
\label{sec:nmII}
In the current section, we will present results of the numerical investigations of Model II. In particular, we seek to find solutions, which allow us to fit the experimental averaged data shown in Tab.~\ref{tab:model_comparison}. From the investigations of Model I, we find that the take-off angle, in the range of feasible values of parameters, is around $0.454$~rad ($26^0$), which is below the values determined experimentally. Thus, we will especially focus on determining parameter ranges which allow us to fit the take-off angle.
\subsection{One-parameter orbit diagrams}
Considering distinct stiffness parameters $k_1\not = k_2$ we seek to find an initial stable periodic solution in view of conducting systematic parameter continuation. We found such an initial solution for the following set of parameters: 
$m = 65~kg$, $\alpha = -0.2531$~rad $(-14.67^0)$, and $u = \dot x = 3.8~m/s\,\, (13.7km/h)$  at $x = 0$, $k_1  = 10000~N/m$ and $k_2 = 18000~N/m$.
\begin{figure}
\centering{\includegraphics[scale=0.4]{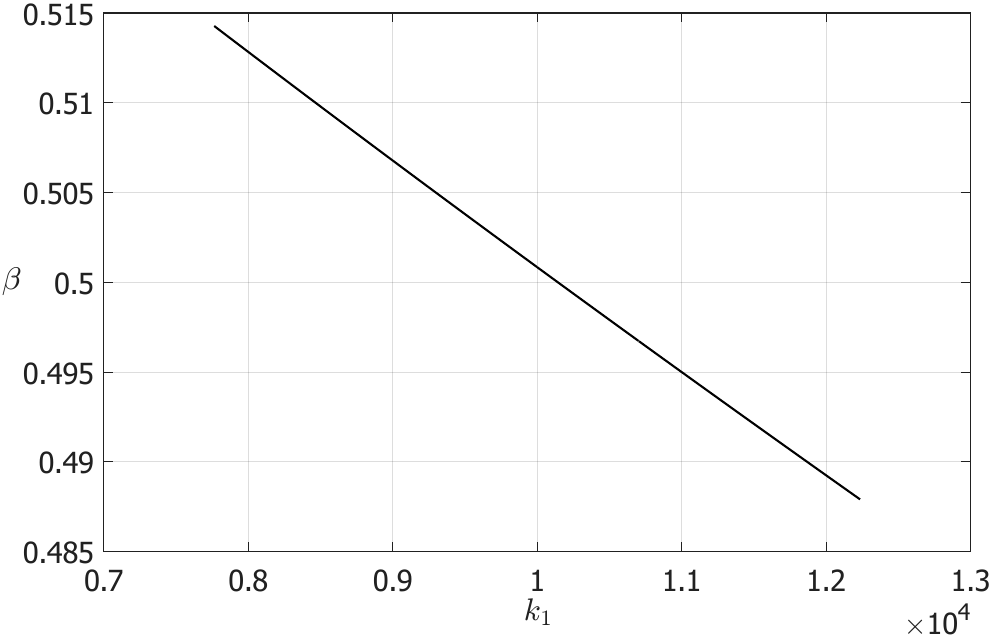}}
\centering{\includegraphics[scale=0.4]{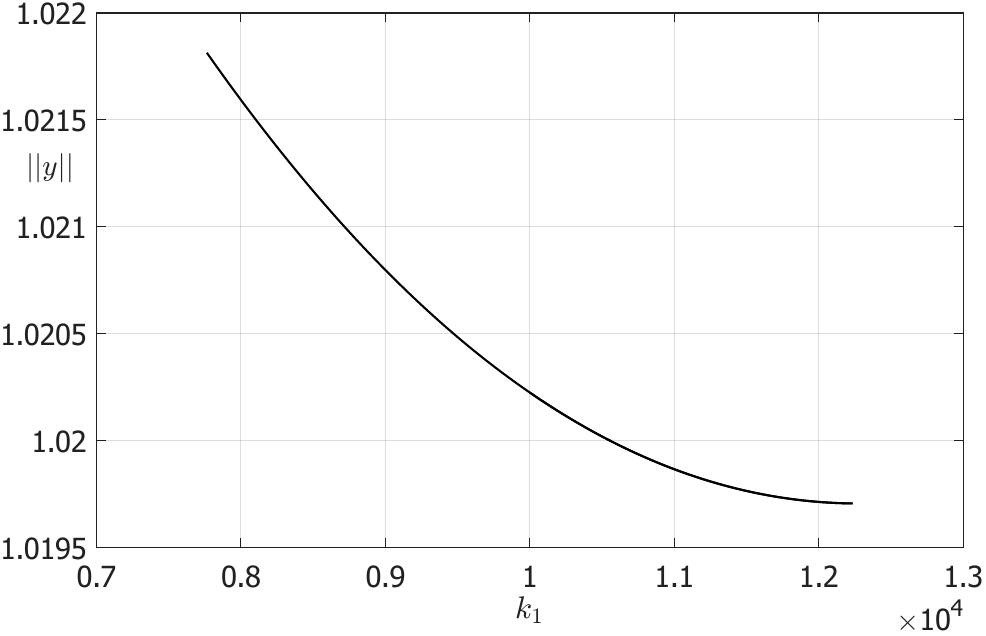}}
\caption{Numerically obtained one-parameter orbit diagram where $m = 65~kg$, $\alpha = -0.2531$~rad $(-14.67^0)$, and $u = \dot x = 3.8~m/s\,\, (13.7~km/h)$  at $x = 0$, $k_2  = 18000~N/m$ are fixed. (Left panel) Variations of take-off angle $\beta$ in radians versus parameter $k_1$ in newtons per meter. (Right panel) Variations of $y\in \Pi$ in meters versus parameter $k_1$ in newtons per meter. Numerical results of Model II.}
\label{fig1:Model2}
\end{figure}
We first vary parameter $k_1$ in view of finding appropriate value of the take-off angle $\beta$. As it can be seen in Fig.~\ref{fig1:Model2} increasing the value of $k_1$ stiffness parameter decreases the value of the take-off angle, whereas decreasing it increase the take-off value up to about $0.506$~rad ($29^0$) for $k_1\approx 7765~N/m$ (see the left panel in the figure - the angle is given in radians). The variations of the maximum height of the center of mass is negligible for the range of $k_1$ parameter variations considered -- see the right panel in the figure. We will now consider varying $k_2$ while keeping $k_1$ fixed to $7765~N/m$. The results are presented in Fig.~\ref{fig2:Model2}.   
\begin{figure}
\centering{\includegraphics[scale=0.4]{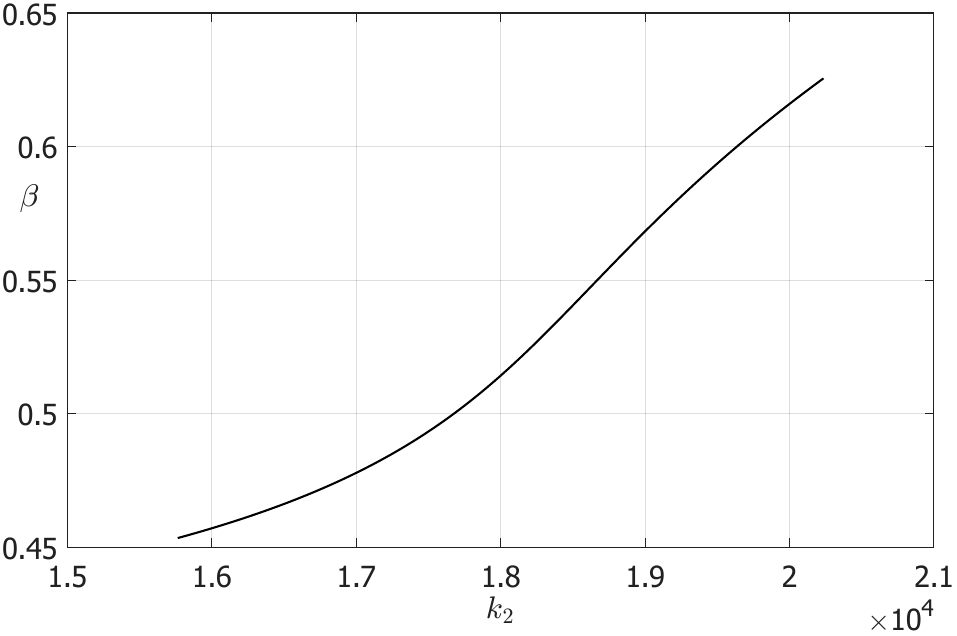}}
\centering{\includegraphics[scale=0.4]{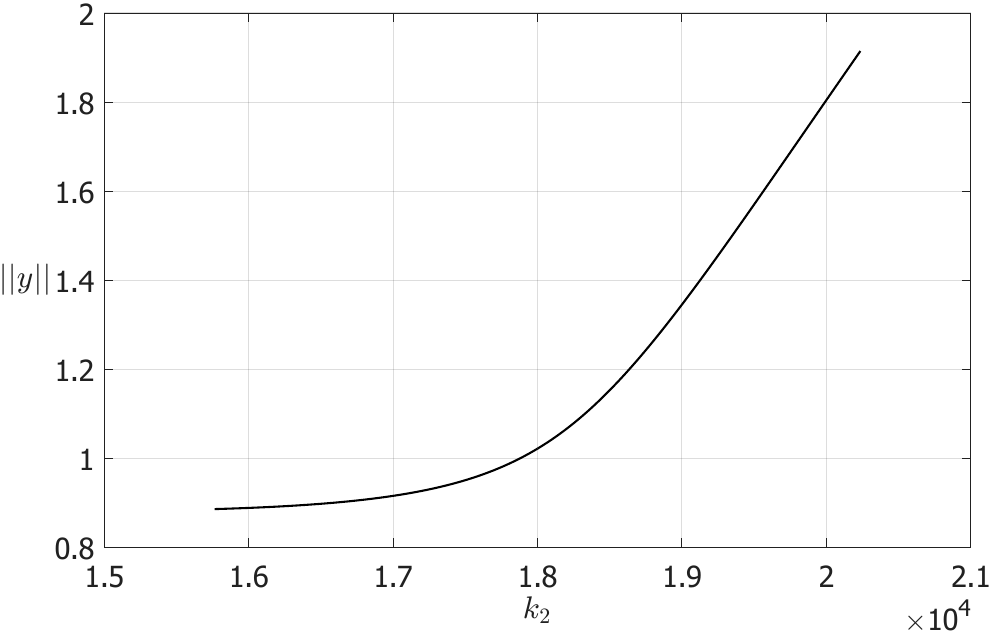}}
\caption{Numerically obtained one-parameter orbit diagram where $m = 65~kg$, $\alpha = -0.2531$~rad $(-14.67^0)$, and $u = \dot x = 3.8~m/s\,\, (13.7~km/h)$  at $x = 0$, $k_1  = 7765~N/m$ are fixed. (Left panel) Variations of take-off angle $\beta$ in radians versus parameter $k_2$ in newtons per meter. (Right panel) Variations of $y\in \Pi$ in meters versus parameter $k_2$ in newtons per meter. Numerical results of Model II.}
\label{fig2:Model2}
\end{figure}
In the figure, we can see that the range of angle $\beta$ is $[0.449-0.62]$~rad $25.7^0$ to $35.5^0$ (see the left panel in Fig.~\ref{fig2:Model2}). Thus we can clearly find a set of parameter values corresponding to the sought value of the take-off angle $\beta\approx 0.593~\text{rad} (34^0)$. The range of values of parameter $k_2$, which is of our interest, lies in the interval $[18000~N/m-18500~N/m]$. However, we still need to find a better fit, since the horizontal velocity of runners used in the experiment, set as the speed of the treadmill, is $3.33~m/s$ ($12~km/h$). We thus conduct one more parameter continuation where we set $\dot x = 3.4~m/s$ ($12.24~km/h$) on $\Pi$. 
Results are shown in Fig.~\ref{fig3:Model2}. The essential feature of this diagram is the fact that to get feasible values of the height of the center of mass, we observe the decrease of the stiffness coefficient (in comparison to results presented in Fig.~\ref{fig2:Model2}). We observe a similar range of the variation of take-off angle $\beta$ as before, that is, as for the case presented when $\rev{u} = \dot x = 3.8~m/s\,\, (13.7~km/h)$  at $x = 0$, and presented in  Fig.~\ref{fig3:Model2}. 
\begin{figure}
\centering{\includegraphics[scale=0.4]{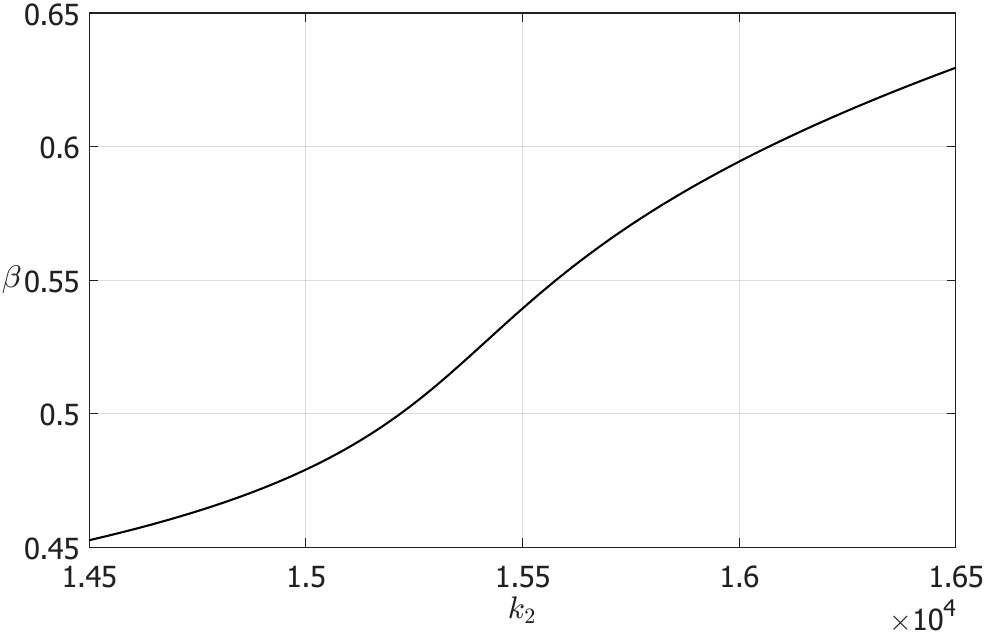}}
\centering{\includegraphics[scale=0.4]{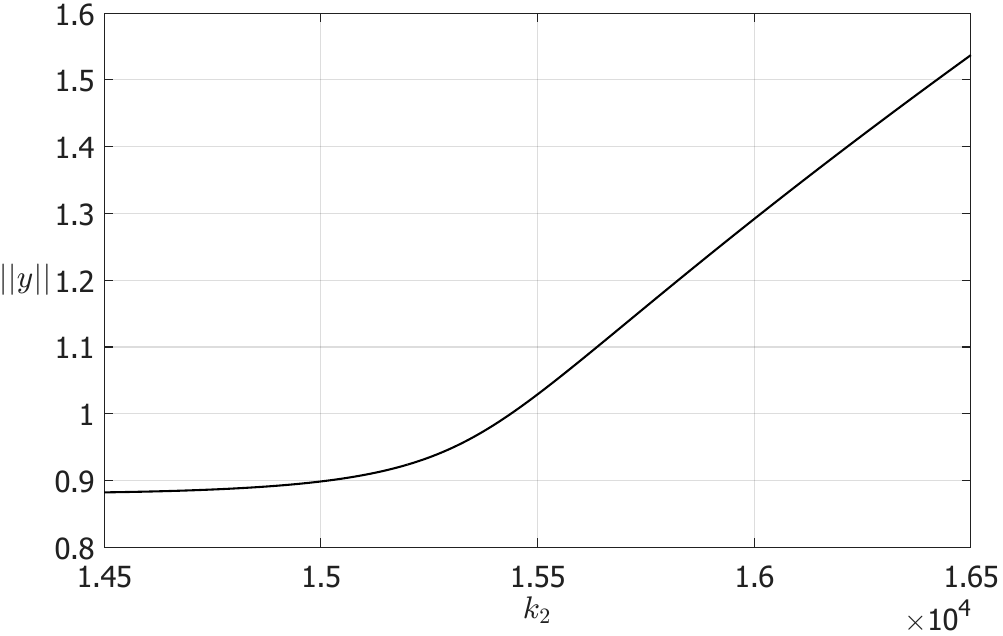}}
\caption{Numerically obtained one-parameter orbit diagram where $m = 65~kg$, $\alpha = -0.2531$~rad  $(-14.67^0)$, and $u = \dot x = 3.4~m/s\,\, (12.24~km/h)$  at $x = 0$, $k_1  = 5000~N/m$ are fixed. (Left panel) Variations of take-off angle $\beta$ in radians versus parameter $k_2$ in newtons per meter. (Right panel) Variations of $y\in \Pi$ in meters versus parameter $k_2$ in newtons per meter. Numerical results of Model II.}
\label{fig3:Model2}
\end{figure}
All the numerical investigations presented allow us to determine the effects of parameter variation on the character of the periodic solution which would fit the experimental data. We add here that all the solutions considered here are stable and in the range of parameters we do not observe  bifurcations. 

Before we present the set of parameter values and the conclusions of our investigations on the biomechanics of running, in the next section we present the experiment which allowed us to determine the values of parameters which we sought to fit.  
\section{Experimental setup and data collection}
\label{sec:data_coll}
\subsection{Experimental setup and measurements}

The experimental analysis was carried out using a motion capture system ({\it Qualisys,s and Arqus cameras}) synchronized with force measurement system ({\it Bertec instrumented treadmill}), which integrates force plates beneath the treadmill belt with the sampling frequency of $960$~Hz. The sampling frequency of the motion capture system was $240~Hz$. Measurements were performed in a two-dimensional coordinate system ({\it 2D}) including the horizontal ($X$) and vertical ($Y$) axes.

%The length of the leg $L$ was defined as the distance between the hip joint center (Arampatzis1999) -- calculated as the mean position between the anterior superior iliac spine ({\it ASIS}) and the posterior superior iliac spine ({\it PSIS}) and the center of pressure ({\it CoP}) recorded by the force platform. The value of $L$ was continuously calculated during the stance phase.

\subsection{Kinematic and kinetic definitions}

%The length of the leg $L$ was defined as the distance between the anterior superior iliac spine (ASIS) and a distal lower-limb marker, with the definition adapted to the specific model considered.  
%For \textbf{Model I}, which accounts for asymmetric leg length during the stance phase, $L$ was measured as the distance between the ASIS and a foot marker (LatFoot) placed on the dorsum of the foot in the region of the second metatarsal head. 
%For \textbf{Model II}, in which asymmetry is introduced through different leg stiffness values, $L$ was defined as the distance between the ASIS and an ankle marker (Ankle) placed on the skin overlying the lateral malleolus. This approach ensured comparable effective leg lengths at touch-down and take-off across models, as large differences in distal marker height primarily originate from foot motion rather than from changes in the proximal segment. 

The length of the leg $L$ was defined as the distance between the anterior superior iliac spine (ASIS) and a distal lower-limb marker, with the definition adapted to the specific biomechanical model considered. %(Fig.~\ref{fig:leg_length_models}).  
In our case, For \textbf{Model~I} and \textbf{Model~II}, which accounts for asymmetric leg-length during the stance phase, $L$ was measured as the distance between the ASIS and a foot marker (LatFoot) placed on the dorsum of the foot in the region of the second metatarsal head. %(Fig.~\ref{fig:leg_length_models}).  
%For \textbf{Model~II}, in which asymmetry is introduced through different leg stiffness values, $L$ was defined as the distance between the ASIS and an ankle marker (Ankle) placed on the skin overlying the lateral malleolus (Fig.~\ref{fig:leg_length_models}). This approach ensured comparable effective leg lengths at touch-down and take-off across models, as large differences in distal marker height primarily originate from foot motion rather than from changes in the proximal segment.

%\begin{figure}[htbp]
%\centering
%\includegraphics[width=0.1\textwidth]{leg.png}
    %\caption{Schematic definition of leg-length $L$ for the two biomechanical models. Leg-length was defined as the distance between the anterior superior iliac spine (ASIS) and a foot marker (LatFoot) placed on the dorsum of the foot near the second metatarsal head. %In Model~II, leg length was defined as the distance between the ASIS and an ankle marker (Ankle) placed over the lateral malleolus. Dashed lines illustrate the effective leg length for each model.
   % }
    %\label{fig:leg_length_models}
%\end{figure}

In both cases, this definition reflects the functional length of the lower limb during stance, and the value of $L$ was calculated frame-by-frame throughout the stance phase. 

The ground reaction force ({\it GRF}) was obtained directly from the force platform as the result of the horizontal ($GRF_X$) and vertical ($GRF_Y$) components:

\begin{equation}
GRF = \sqrt{GRF_X^2 + GRF_Y^2}.
\end{equation}

The touch-down moment ({\it TD}) was defined as the first occurrence of a nonzero center of pressure {\it CoP} signal, while take-off ({\it TO}) was defined as the disappearance of the {\it CoP} signal.
The CoP is defined as the point of application of the resultant ground reaction force (GRF) vector acting on the foot.

The choice of CoP as an auxiliary signal for determining the boundaries of the stance phases stemmed from the nature of the analyzed phenomenon. The objective was not merely to establish whether a force was acting on the platform, but to determine the interval in which the point of application of this force was stably tracked. The CoP trajectory provides additional information regarding the spatial localization of the load and enables the detection of the end of reliable contact, particularly in situations where the GRF exhibits a long tail or a slow return to baseline values.

\subsection{Linear leg stiffness estimation}

Depending on the model considered, leg stiffness can be estimated experimentally using ground reaction forces ($GRF$) and leg length. For \textbf{Model I} (constant stiffness), the classical definition by McMahon (1987) (\cite{McMahon1987}):
\begin{equation}
k = \frac{GRF_{max}}{L_{TD} - L_{min}},
\label{eq:kdef}
\end{equation}
where $GRF_{max}$ is the maximal resultant force, $L_{TD}$ is the leg length at touch-down, and $L_{min}$ is the minimal leg length[cite: 468]. For \textbf{Model II} (asymmetric stiffness), the transition occurs at $L_{min}$ ($\Theta=0$), dividing the stance into braking ($k_1$, eccentric work) and propulsion ($k_2$, concentric work) subphases. As suggested in \cite{struzik2021application}, these separate subphases are defined respectively as:
\begin{equation}
k_{1} = \frac{GRF_{L_{min}}}{L_{TD} - L_{min}} \quad \text{and} \quad k_{2} = \frac{GRF_{L_{min}}}{L_{TO} - L_{min}},
\label{eq:stfK1_K2}
\end{equation}
where $GRF_{L_{min}}$ is the force at minimal leg length, and $L_{TO}$ is the leg length at take-off.

\subsection{Participants and extraction of kinematic variables}
\label{sec:pdp}
The study group consisted of four healthy adult participants (two females and two males), all of whom were free from musculoskeletal injuries at the time of data collection. 
Participants ranged in age from 23 to 38 years, with body height between 1.62 and 1.86~m and body mass between 51 and 74.6~kg.

The mean velocity of the center of mass (\textit{CoM}) was approximated using the speed of the treadmill belt, under the assumption of a constant running pace throughout each trial. For each participant, all parameters were averaged over 4--6 consecutive steps in order to reduce stride-to-stride variability and to obtain representative values for a given running speed (\cite{Morin2005}). 

Additionally, the minimum and maximum \textit{CoM} velocities relative to the treadmill speed were calculated to quantify within-step fluctuations in forward motion. The minimum value reflects the deceleration of the \textit{CoM} during the braking phase following touch-down, whereas the maximum value reflects the acceleration occurring during the propulsion phase preceding take-off. On average, the minimum deviation of \textit{CoM} velocity was $-0.36$ m/s, while the maximum deviation was $0.31$ m/s (\cite{Hamner2010, InostrozaRios2025TemporalStructure}).

The key kinematic parameters are summarized in Table \ref{tab:model_comparison}.

%\begin{table}[htbp]
%\centering
%\makebox[1\textwidth]{%
%\begin{tabular}{lcccccccc}
%\hline
%Model 
%& $K_1$ [kN/m] 
%& $K_2$ [kN/m] 
%& $K$ [kN/m] 
%& $L_{TD}$ [m] 
%& $L_{TO}$ [m] 
%& $\alpha$ [$^\circ$] 
%& $\beta$ [$^\circ$] 
%& Speed [km/h] \\
%\hline
%Model I  
%& -- 
%& -- 
%& 33.08 
%& 0.91 
%& 0.97 
%& $-14.67$ 
%& 34.35 
%& 12.00 \\

%Model II 
%& 27.83 
%& 16.26 
%& -- 
%& 0.95 
%& 0.88 
%& $-14.33$ 
%& 36.55 
%& 12.00 \\
%\hline
%\end{tabular}
%}
%\caption{Mean values of leg stiffness parameters ($K_1$, $K_2$, $K$) and selected kinematic quantities, including leg length at touch-down ($L_{TD}$) and take-off ($L_{TO}$), touchdown and take-off angles ($\alpha$, $\beta$), and running speed.}

%\label{tab:model_comparison}
%\end{table}

%\begin{table}[htbp]
%\centering
%\makebox[1\textwidth]{%
%\begin{tabular}{lcccccccc}
%\hline
%Model 
%& $K_1$ [kN/m] 
%& $K_2$ [kN/m] 
%& $K$ [kN/m] 
%& $L_{TD}$ [m] 
%& $L_{TO}$ [m] 
%& $\alpha$ %[$^\circ$] 
%& $\beta$ [$^\circ$] 
%& Speed [km/h] \\
%\hline
%Model I  and II
%& -- 
%& -- 
%& 33.08 
%& $0.91$ 
%& $0.97$ 
%& $-14.67$ 
%& $34.35$ 
%& $12.00$ \\

%Model II 
%& 27.83 
%& 16.26 
%& -- 
%& 0.95 
%& 0.88 
%& $-14.33$ 
%& 36.55 
%& 12.00 \\
%\hline
%\end{tabular}
%}
%\caption{Mean values of selected kinematic quantities, including leg length at touch-down ($L_{TD}$) and take-off ($L_{TO}$), touchdown and take-off angles ($\alpha$, $\beta$), and running speed.}
%\label{tab:model_comparison}
%\end{table}

\begin{table}[htbp]
\centering
\caption{Mean values of selected kinematic quantities, including leg length at touch-down ($L_{TD}$) and take-off ($L_{TO}$), touchdown and take-off angles ($\alpha$, $\beta$). Running speed is that of the treadmill.}
\makebox[1\textwidth]{%
\begin{tabular}{lcccccccc}
\hline
Model  
& $L_{TD}$ [m]  
& $L_{TO}$ [m]  
& $\alpha$ [$^\circ$]  
& $\alpha$ [rad]  
& $\beta$ [$^\circ$]  
& $\beta$ [rad]  
& Speed [km/h]  
& Speed [m/s] \\ \hline
Model I and II 
& 0.91  
& 0.97  
& $-14.67$  
& $-0.2560$  
& $34.35$  
& $0.5995$  
& $12.00$  
& $3.3333$ \\ \hline
\end{tabular}
}
\label{tab:model_comparison}
\end{table}

For \textbf{Model I} and \textbf{Model II}, the mean ratio of leg length at take-off to touch-down was $L_{TO}/L_{TD} = 1.07$, while the ratio of take-off to touch-down angles was $\beta/\alpha = -2.34$, indicating greater leg extension during take-off. %compared to angular deflection at touch-down.

\section{Discussion}
\label{sec:parf}
\begin{figure}
\centering{\includegraphics[scale=0.6]{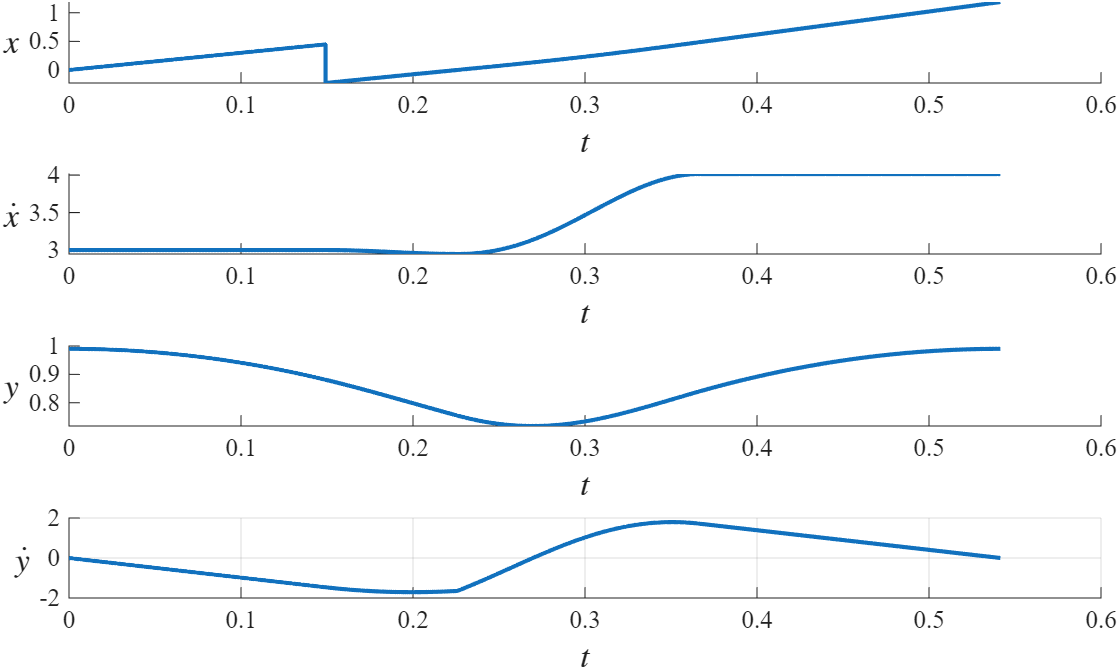}}
%\centering{\includegraphics[scale=0.6]{figures/fig1_phspm2.png}}
\caption{ %(Top panel) 
Times series plots of stable solution for $m = 65~kg$, $\alpha = -0.2531~\text{rad} (-14.67^0)$, and $u = \dot x = 3~m/s\,\, (10.8~km/h)$ at $x = 0$, $k_1  = 6000~N/m$ and $k_2 = 13100~N/m$ are fixed, and with $\beta = 0.524$~rad ($30^0$). %(Bottom panel) Corresponding phase space representation of the limit cycle on $(y,\dot y)$ subspace.
}
\label{figDf1:Model2}
\end{figure}

\begin{figure}
\centering{\includegraphics[scale=0.6]{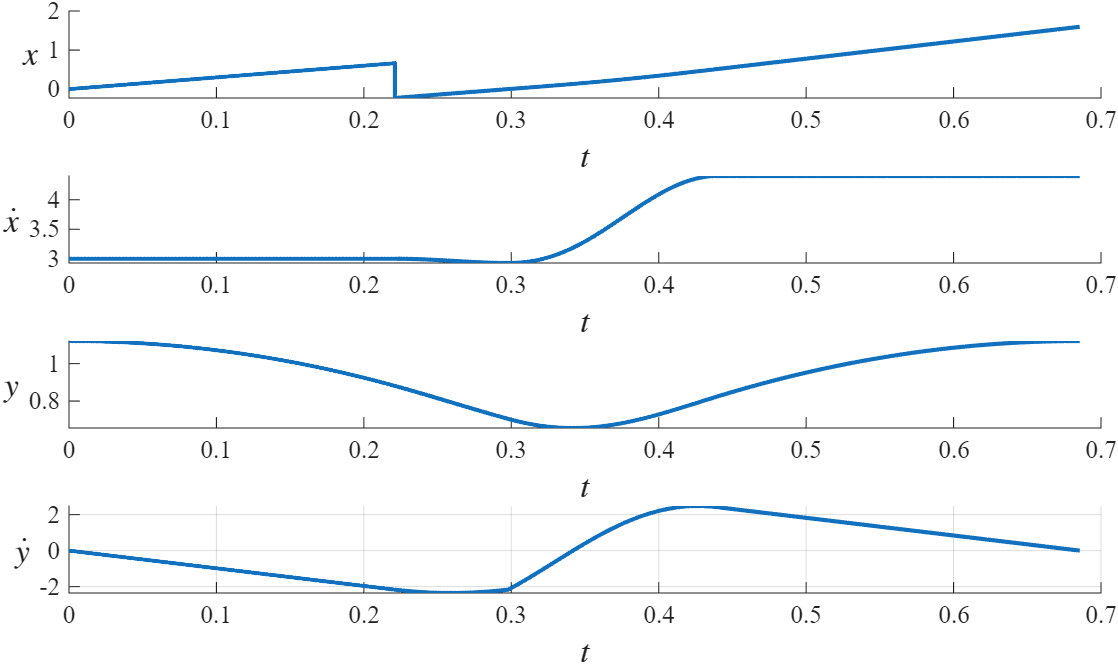}}
%\centering{\includegraphics[scale=0.6]{figures/fig2_phspm2.png}}
\caption{ %(Top panel) 
Times series plots of stable solution for $m = 65~kg$, $\alpha = -0.2531~\text{rad} (-14.67^0)$, and $u = \dot x = 3~m/s\,\, (10.8~km/h)$  at $x = 0$, $k_1  = 6000~N/m$ and $k_2 = 13200~N/m$ are fixed, and with $\beta = 0.5565$~rad ($31.9^0$). %(Bottom panel) Corresponding phase space representation of the limit cycle on $(y,\dot y)$ subspace.
}
\label{figDf2:Model2}
\end{figure}

By considering the bifurcation diagrams presented in Sec.~\ref{sec:nmI} and \ref{sec:nmII} and experimental results given in Sec.~\ref{sec:pdp}, Tab.~\ref{tab:model_comparison}, we may isolate a set of parameter values which would describe the running dynamics. First of all, it seems that to get the appropriate values for asymmetry of the touch-down and take-off angles, we need to consider the model with distinct stiffness coefficients as well as two distinct natural spring-leg lengths, that is model two. The bifurcation diagrams seem to suggest that decreasing the value of $k_1$ with appropriately adjusted $k_2$ allows to obtain a take-off angle of approximately $0.524$~rad ($30^0$) without too large values of the maximum height of the center of mass and with an appropriate running horizontal velocity. If we consider trends which emerge from the bifurcation diagrams presented in Fig.~\ref{fig4}-Fig.~\ref{fig3:Model2}, we can see that i) decreasing the value of the stiffness coefficients $k_1$ and $k_2$ with ii) the simultaneous decrease of the running horizontal velocity allows to fit parameters such that the take-off angle is increased to values of approximately $0.524$~rad ($30^0$) with the appropriate values of horizontal velocity and the height of the center of mass. Such candidate solutions are shown in Fig.~\ref{figDf1:Model2} and \ref{figDf2:Model2}. 

In particular, in Fig.~\ref{figDf1:Model2}, we present time series plots as well as phase space asymptotic solution corresponding to the fixed point, and hence to stable running gait for $m = 65~kg$, $\alpha = -0.2531~\text{rad} (-14.67^0)$, $u = \dot x = 3~m/s\,\, (10.8~km/h)$ at $x = 0$, $k_1  = 6000~N/m$ and $k_2 = 13100~N/m$. The take-off angle for this solution is $\beta \approx 0.524~\text{rad} (30^0).$ We note that the $y$-variable variation as well as the variation of the horizontal velocity satisfy the experimental values even though the take-off angle $\beta$ is below $0.593$~rad ($34^0$). 

Consider now Fig.~\ref{figDf2:Model2}. We increase the value of the stiffness coefficient to $k_2 = 13200~N/m$ keeping the other parameters set to the same values as before, i.e. $m = 65~kg$, $\alpha = -0.2531~\text{rad}
 (-14.67^0)$, $u = \dot x = 3~m/s\,\, (10.8~km/h)$ at $x = 0$, $k_1  = 6000~N/m$. We obtain a periodic solution with a higher take-off angle $\beta \approx$ $0.557$~rad ($31.9^0$). However the variation of the horizontal velocity $\dot x$ exceeds the values verified experimentally. That is we observe the variation of $\dot x$ during the stance phase in the range between $3.2~m/s$ up to $4.2~m/s$ (roughly between $11.5-15.1~km/h$) which is roughly $66\%$ higher than measured experimentally as explained in Sec.~\ref{sec:pdp}. Hence, we propose that it is the former set of parameters which is a candidate fit describing human running with an average velocity of $3.33~m/s$ ($12~km/h$).  
\section{Conclusions}
\label{sec:concl}

Experimental data indicate natural within-step fluctuations in horizontal center of mass velocity, characterized by an average decrease of $0.36~\text{m/s}$ following foot strike and an increase of $0.31~\text{m/s}$ before take-off. Our model successfully replicates these fluctuations, computing a transient velocity reduction to approximately $3~\text{m/s}$ during the stance phase and acceleration to $3.8~\text{m/s}$ at take-off (for a mean speed of $3.33~\text{m/s}$). This convergence with empirical data validates the structural accuracy of the proposed model.

Lower limb stiffness is actively regulated by the neuromuscular system, transitioning from eccentric work (energy absorption during braking) to concentric work (elastic energy release during propulsion). Numerical simulations using the asymmetric spring-loaded inverted pendulum (Model II) demonstrate that reducing the stiffness coefficient during the braking phase ($k_1$) is essential to reproduce these phase-dependent dynamics and achieve an asymmetric take-off angle consistent with human running biomechanics. This confirms that excessive initial leg stiffness is disadvantageous; instead, sufficient compliance and eccentric muscle activity are critical for effective impact energy absorption and preparation for subsequent gait phases (\cite{douglas2020reactive,derrick1998energy,davis2021leg,tai2025adaptive}).

Crucially, substituting the raw experimental data from Table \ref{tab:model_comparison} into Eq. (\ref{eq:stfK1_K2}) mathematically leads to a regime where $k_1 > k_2$, because the greater leg extension at take-off results in a larger denominator for $k_2$ ($L_{TO} > L_{TD}$). This stands in direct contradiction to actual running physics and numerical findings. Consequently, such a direct experimental calculation fails to reflect the active neuromuscular modulation of leg stiffness, yielding an artifact of pure geometry rather than true physical behavior. This clear limitation of direct calculation justifies the utilization of asymmetric models with variable stiffness parameters and distinct natural spring-leg lengths.

Finally, our modeling suggests that to correctly predict the stiffness coefficients during running, a macroscopic model such as the one proposed in the current work may be utilized. As it was shown in \cite{GaMiMcLTa2022}, the stiffness of the muscle-tendon complex is an actively controlled system, so to estimate these values one may use model fitting of quantities that are relatively easy to measure and then perform a parameter continuation as presented here.

An important question left for future work is how the overall stiffness coefficient may be appropriately measured, and how the obtained values may be used in sports training.

\section*{Acknowledgements}
Parameter ranges used in the numerical simulations were derived from laboratory-based experimental data collected at East Carolina University, with Dr. Stacey Meardon and Dr. Allison Gruber serving as co--principal investigators.

%For \textbf{Model II}, the mean ratio $L_{TO}/L_{TD}$ was $0.93$, whereas the angle ratio $\beta/\alpha$ reached $-2.55$, reflecting a reduced leg length at take-off accompanied by a relatively larger angular asymmetry between touch-down and take-off.
% Use the style of numbering in square brackets.
% If nothing is used, default style will be taken.
%\begin{enumerate}[a)]
%\item 
%\item 
%\item 
%\end{enumerate}  

%\begin{itemize}
%\item 
%\item 
%\item 
%\end{itemize}  

%\begin{description}
%\item[]
%\item[] 
%\item[] 
%\end{description}  

%\clearpage %%Remove this from your manuscript

% Figure
%\begin{figure}%[]
%  \centering
%    \includegraphics{}
%    \caption{}\label{fig1}
%\end{figure}

%\begin{table}%[]
%\caption{}\label{tbl1}
%\begin{tabular*}{\tblwidth}{@{}LL@{}}
%\toprule
%  &  \\ % Table header row
%\midrule
% & \\
% & \\
% & \\
% & \\
%\bottomrule
%\end{tabular*}
%\end{table}

% Uncomment and use as the case may be
%\begin{theorem} 
%\end{theorem}

% Uncomment and use as the case may be
%\begin{lemma} 
%\end{lemma}


%\section{}\label{}

\printcredits

Declaration of generative AI and AI-assisted technologies in the manuscript preparation process

During the preparation of this work, Piotr Kowalczyk used Gemini for checking the English language. The author reviewed and edited the output as needed and takes full responsibility for the content of the published article. 
%\bibliographystyle{cas-model2-names}

%\bibliography{ref}



\end{document}